\documentclass[final,5p,times,twocolumn]{elsarticle}
\usepackage{amsmath,amssymb,graphicx}
\usepackage{booktabs,microtype,balance}
\usepackage{xcolor}
\definecolor{linkblue}{RGB}{24,71,127}
\usepackage[colorlinks=true,allcolors=linkblue]{hyperref}
\hypersetup{pdftitle={The high-energy neutrino halo of the Sun},
            pdfauthor={Seong Chan Park}}
\journal{Physics Letters B}
\biboptions{sort&compress}
\newcommand{\Rsun}{R_\odot}
\newcommand{\AU}{\mathrm{AU}}
\newcommand{\Ecr}{E_{\rm CR}}
\newcommand{\nH}{n_{\rm H}}
\newcommand{\NH}{N_{\rm H}}
\newcommand{\EB}{E_{\rm B}}
\newcommand{\epss}{\epsilon^*}
\newcommand{\cm}{\,\mathrm{cm^2}}
\newcommand{\fl}{\,\mathrm{GeV\,cm^{-2}\,s^{-1}}}
\newcommand{\sr}{\,\mathrm{sr}^{-1}}
\newcommand{\numu}{\nu_\mu+\bar\nu_\mu}
\newcommand{\slab}{\sigma_{\rm lab}}
\newcommand{\los}{\mathrm{los}}
\newcommand{\dd}{\mathrm{d}}
\ifdefined\pdfsuppresswarningpagegroup\pdfsuppresswarningpagegroup=1\fi
\begin{document}
\begin{frontmatter}

\title{The high-energy neutrino halo of the Sun}
\author{Seong Chan Park}
\address{Department of Physics, Yonsei University, Seoul 03722, Republic of Korea\\
School of Physics, Korea Institute for Advanced Study, Seoul 02455, Republic of Korea}

\begin{abstract}
Cosmic rays colliding with coronal gas, solar wind protons and solar fusion neutrinos produce a high-energy neutrino halo around the Sun.
We calculate its spectrum and angular profile.
The densities of wind protons and fusion neutrinos fall as $r^{-2}$ with distance $r$ from the solar center.
Both components therefore have a surface brightness that falls approximately as $1/\theta$ with angular separation $\theta$ from the Sun.
At neutrino energy $E=1$~TeV, the corona and wind yield an energy flux per logarithmic interval of $E^2\Phi=(0.3$--$2.6)\times10^{-14}\fl$, depending on the coronal density.
Here $\Phi$ is the differential $\numu$ flux integrated from the limb to $5^\circ$.
For boosted solar neutrinos of all flavors within $5^\circ$, the Standard Model predicts $7\times10^{-28}\fl$ at the same energy.
We relate the neutrino energy gain in the solar frame to the energy loss in the cosmic-ray rest frame.
For interactions constrained by Earth opacity, we obtain a conditional upper bound of $4\times10^{-19}\fl$ on the logarithmic mean of the boosted energy flux over 1--10~TeV. 
\end{abstract}

\end{frontmatter}
\hypersetup{citecolor=linkblue,linkcolor=linkblue,urlcolor=linkblue}

\section{Introduction}
\label{sec:intro}

The Sun should appear larger in high-energy neutrinos than in visible light.
Cosmic rays (CRs) passing outside the disk can encounter coronal gas, the solar wind or neutrinos streaming from the core.
How bright is the resulting halo, and can its angular profile distinguish these targets?

On the disk, CR collisions in the lower atmosphere produce mesons whose decays yield gamma rays and neutrinos.
Most arrive within the solar angular radius $\theta_\odot\simeq0.27^\circ$.
Fermi-LAT and HAWC have detected the gamma-ray disk at GeV and TeV energies, respectively~\cite{FermiSun2011,HAWCSun2023}.
IceCube has tested predictions for the solar atmospheric neutrino flux~\cite{Ingelman1996,Arguelles2017,Ng2017,Edsjo2017} and set upper limits~\cite{IceCubeSolar2021,IceCubeSolar10yr2025}.
In its ten-year search for dark matter annihilation in the Sun, IceCube also fitted a two-component model of conventional and solar atmospheric neutrinos.
The resulting disk limit, 2.48 times the nominal prediction of Arg\"uelles et al.~\cite{Arguelles2017,IceCubeSolar10yr2025}, provides a benchmark for the halo.
\begin{figure}[t]
\centering
\includegraphics[trim=0 0 0 5bp,clip,width=\columnwidth]{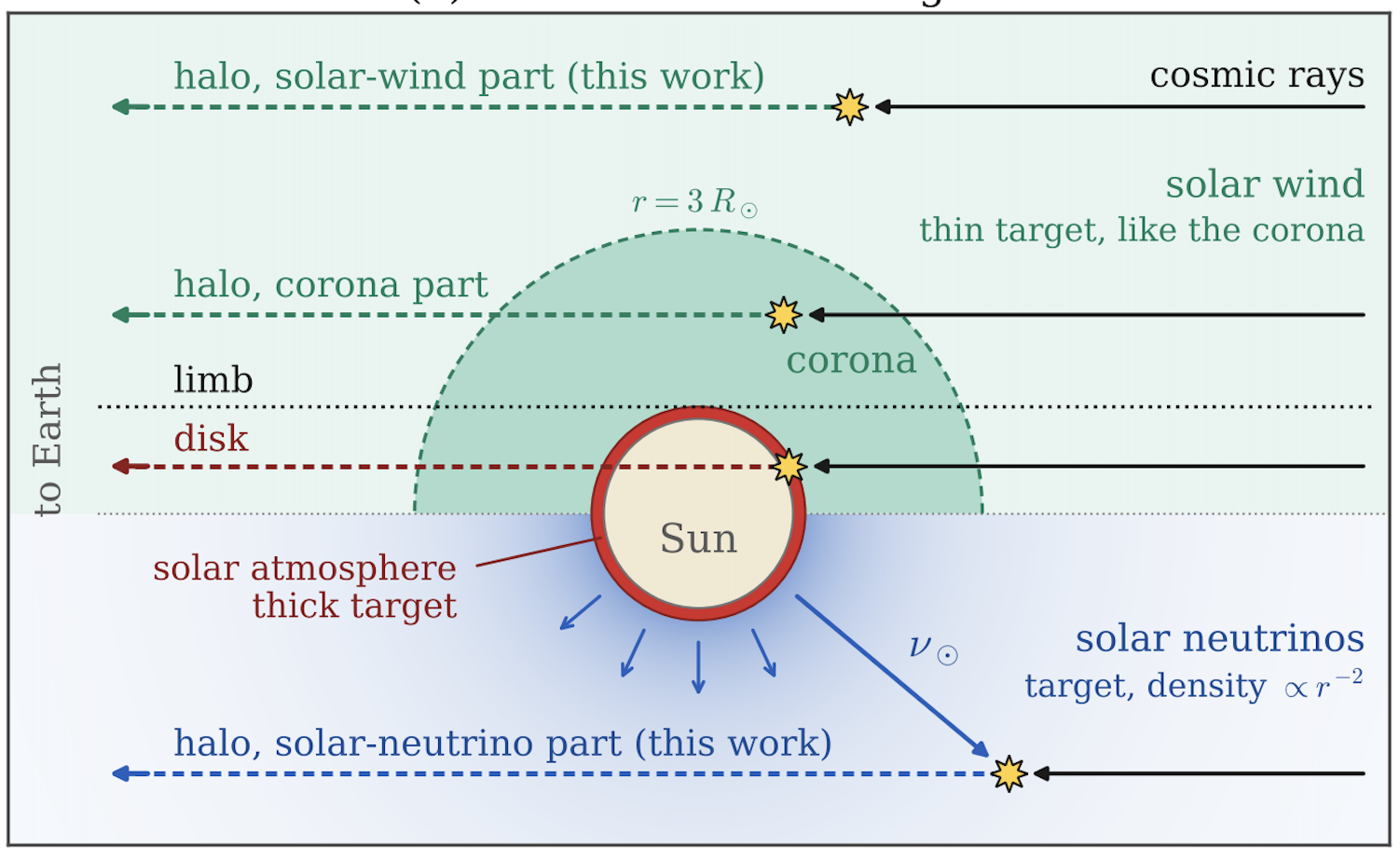}
\caption{Neutrino production along CR trajectories near the Sun.
Solid black arrows indicate incident CRs. Dashed arrows show neutrinos directed toward Earth from the disk (red), gas halo (green), and boosted halo (blue).
Stars mark interactions. The arc lies at a distance $r=3\Rsun$ from the solar center, where $\Rsun$ is the solar radius.
The schematic was prepared with AI assistance (Claude Fable 5.2).}
\label{fig:sky}
\end{figure}

Beyond the limb, CR collisions in the corona and wind produce a \emph{gas halo} (Fig.~\ref{fig:sky} and Table~\ref{tab:components}).
We adopt the coronal boundary of Banik et al.~\cite{Banik2017} at $3\Rsun$ ($0.8^\circ$ as seen from Earth). We extend the calculation into the wind.

The proton--proton ($pp$) chain and the carbon--nitrogen--oxygen (CNO) cycle produce neutrinos in the core~\cite{SNO2002,SK2016,Borexino2021,BorexinoCNO2020}.
The B16-GS98 solar model~\cite{Vinyoles2017} predicts a flux of $5.98\times10^{10}\,\mathrm{cm^{-2}\,s^{-1}}$ at Earth from the $pp$ reaction alone.
A CR can transfer energy to a fusion neutrino $\nu_\odot$,
\begin{equation}
 \nu_\odot+\mathrm{CR}\longrightarrow\nu_{\rm B}+X ,
 \label{eq:process}
\end{equation}
where $\nu_{\rm B}$ is the boosted neutrino and $X$ denotes the rest of the final state.
This process produces a \emph{boosted halo}.
Its electromagnetic analogue, inverse Compton scattering of sunlight by CR electrons~\cite{Moskalenko2006,OrlandoStrong2007,OrlandoStrong2008}, accounts for the extended gamma-ray emission observed by Fermi-LAT~\cite{FermiSun2011}.
\begin{table}[t]
\centering
\caption{Solar neutrino sources and their angular signatures.
$\theta$ is the angular separation from the solar center and $\theta_\odot$ the angular radius of the disk. The core size depends on the reaction~\cite{Bahcall2006}.
The last two rows give the approximate falloff of the surface brightness outside the inner halo.}
\label{tab:components}
\footnotesize
\setlength{\tabcolsep}{3pt}
\begin{tabular*}{\columnwidth}{@{\extracolsep{\fill}} lll@{}}
\toprule
Component & Production mechanism & Angular signature\\
\midrule
Core & Nuclear fusion~\cite{SNO2002,SK2016,Borexino2021,BorexinoCNO2020} & $\theta\sim 0.05^\circ$\\
Disk & CRs on lower atmosphere~\cite{Ingelman1996,Arguelles2017,Ng2017,Edsjo2017} & $\theta\lesssim\theta_\odot$\\
Gas halo & CRs on coronal gas~\cite{Banik2017} & $\theta_\odot<\theta\lesssim0.8^\circ$\\
           & CRs on solar wind & $\sim1/\theta$\\
Boosted halo & CRs on fusion neutrinos & $\sim1/\theta$\\
\bottomrule
\end{tabular*}
\end{table}

CRs can also boost dark matter~\cite{BringmannPospelov2019,EmaSalaSato2019,Jho2020CRDM}, relic neutrinos~\cite{Ciscar2024,Herrera2025,Zhang2026coherent,Herrera2026CnuB}, and supernova neutrinos in the diffuse background~\cite{Sandrock2025DSNB} or near their source~\cite{HerreraHoriuchi2026SN}.
Energetic neutrinos can themselves boost dark matter~\cite{Jho2021nuBDM}.
To our knowledge, this is the first calculation of the solar wind and boosted fusion neutrino contributions to the halo.

Could new interactions raise the boosted flux to the level of the gas halo?
We address this question by relating CR upscattering to neutrino transmission through the Earth.

\section{Neutrino production in the corona and solar wind}
\label{sec:gas}

At neutrino energy $E$ and angular separation $\theta$ from the solar center, the differential intensity $I_\nu(E,\theta)$ counts neutrinos per unit area, time, energy and solid angle.
Integrating over a sky region $\Delta\Omega$ gives the differential number flux $\Phi(E)=\int_{\Delta\Omega} I_\nu(E,\theta)\,\dd\Omega$.
Thus $E^2 I_\nu$ and $E^2\Phi$ give the surface brightness and energy flux per logarithmic energy interval, respectively.
For the gas halo we integrate from the limb to $5^\circ$, the outer radius of the seven-year IceCube search region~\cite{IceCubeSolar2021}.
The boosted signal also extends across the disk, so we use the full $5^\circ$ cone.
\begin{figure*}[t]
\centering
\begin{minipage}[t]{\columnwidth}
\centering
\includegraphics[width=\columnwidth]{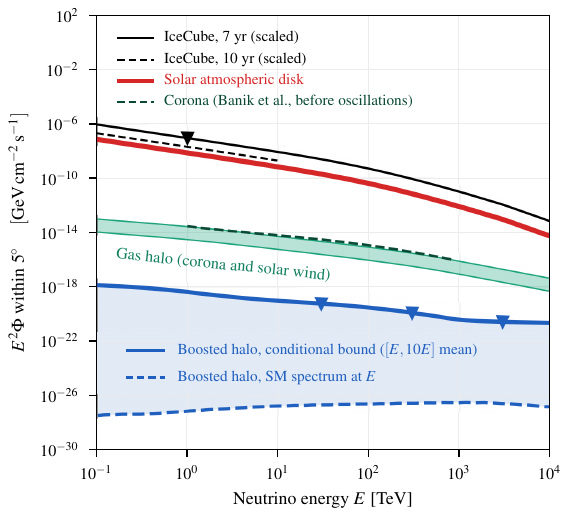}
\caption{Energy flux $E^2\Phi$ within $5^\circ$ of the Sun.
The black curves rescale the disk spectrum (red) to the IceCube disk limits at 1~TeV~\cite{IceCubeSolar2021,IceCubeSolar10yr2025}.
The green band spans the gas models outside the limb after flavor mixing. The dashed green curve shows the coronal model of Ref.~\cite{Banik2017} before mixing.
The dashed blue curve gives the Standard Model (SM) prediction at $E$. The solid blue curve bounds the logarithmic mean over $[E,10E]$ under the assumptions of Sec.~\ref{sec:max}.
In both figures, downward triangles indicate upper limits or bounds. The blue shading has no statistical meaning.}
\label{fig:spectrum}
\end{minipage}\hfill
\begin{minipage}[t]{\columnwidth}
\centering
\includegraphics[width=\columnwidth]{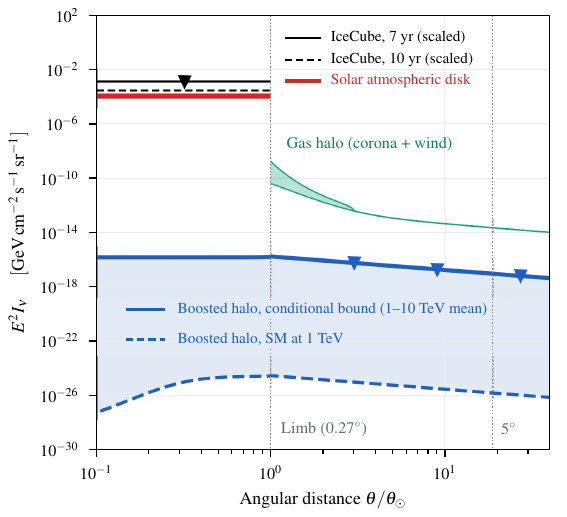}
\caption{Surface brightness $E^2 I_\nu$ versus angular separation in units of the solar angular radius $\theta_\odot$. Vertical lines mark the limb and $5^\circ$.
At 1~TeV we distribute the disk flux (red) and the IceCube reference fluxes (black) uniformly over the disk.
The gas profiles (green) differ most near the limb.
The dashed blue curve shows the SM boosted signal at 1~TeV, including solar absorption.
The solid blue curve gives the conditional upper bound on the 1--10~TeV mean, neglecting solar absorption.
In both figures, the blue curves include all boosted flavors.}
\label{fig:brightness}
\end{minipage}
\end{figure*}

At distance $\ell$ from Earth along the line of sight, the heliocentric distance $r$ satisfies $r^2=D^2+\ell^2-2D\ell\cos\theta$, where $D=1\,\AU$ is the Earth--Sun distance.
Let $\nH(r)$ and $n_e(r)$ be the local number densities of hydrogen nuclei and free electrons, respectively, in $\mathrm{cm^{-3}}$.
We assume 1.1 free electrons per hydrogen nucleus in the ionized gas, so $\nH=n_e/1.1$.
The hydrogen column density, or number of hydrogen nuclei per unit area along the line of sight, is
\[
 \NH(\theta)=\int_0^\infty \nH\bigl(r(\ell,\theta)\bigr)\,\dd\ell
 \qquad [\mathrm{cm}^{-2}].
\]

Outside the limb the gas is optically thin to CRs.
To account for heavier nuclei in both the CR flux and the target gas, we multiply the neutrino yield from CR protons on hydrogen by the dimensionless nuclear enhancement factor $\varepsilon_M$.
Let $E_p$ be the proton energy and $\xi=E/E_p$ the fraction carried by a neutrino.
The intensity is then
\begin{equation}
 I_\nu(E,\theta)=\NH(\theta)\,\varepsilon_M
 \int_E^\infty\!\frac{\dd E_p}{E_p}\,
 J_p(E_p)\,\sigma_{pp}^{\rm inel}(E_p)\,
 F_\nu(\xi,E_p).
\label{eq:had}
\end{equation}
Here $J_p$ is the differential CR proton intensity and $\sigma_{pp}^{\rm inel}$ the inelastic $pp$ cross section.
Each collision produces on average $F_\nu(\xi,E_p)\,\dd\xi$ neutrinos in the interval $[\xi,\xi+\dd\xi]$.
We use the cross section and yield of Kelner et al.~\cite{KAB2006}.
Above 100~TeV we extrapolate the DAMPE proton spectrum~\cite{DAMPE2019} with index 2.85 up to 3~PeV and 3.3 thereafter.
For the neutrino yield we adopt a constant $\varepsilon_M\simeq1.8$~\cite{Mori2009}, based on Mori's estimate of 1.84 for hadronic gamma-ray production at a CR kinetic energy of 10~GeV per nucleon.
This approximation neglects the dependence of the enhancement on energy and composition~\cite{KMO2014}.
Assuming equal flavor fractions at Earth, we obtain the muon neutrino and antineutrino brightness
\[
 E^2 I_{\numu}(1\,\mathrm{TeV},\theta)
 =6.0\times10^{-30}
 \frac{\NH(\theta)}{\mathrm{cm}^{-2}}\fl\sr .
\]

We compare three gas profiles.
The first extrapolates the electron density of Leblanc et al.~\cite{Leblanc1998} inward from $1.8\Rsun$ to the limb.
The second joins the Baumbach--Allen corona~\cite{Allen1947} to a wind with a hydrogen density of $5\,\mathrm{cm}^{-3}$ at 1~AU.
The third uses the dense barometric corona of Mann et al.~\cite{Mann1999}, as in Ref.~\cite{Banik2017}, and joins it to the Leblanc wind at $3\Rsun$.
The respective limb columns are $6\times10^{18}$, $2\times10^{19}$, and $3\times10^{20}\,\mathrm{cm}^{-2}$.

For a sightline entirely in the wind, take $\nH(r)=\nH(D)(D/r)^2$ with $\nH(D)=5$--$6.5\,\mathrm{cm}^{-3}$.
The column integral then gives, for $\theta$ in radians,
\[
 \NH(\theta)=\nH(D)D\,\frac{\pi-\theta}{\sin\theta}.
\]
At small angles $\NH\propto1/\theta$ while the annular solid angle $\dd\Omega\simeq2\pi\theta\,\dd\theta$ grows with $\theta$.
Equal angular widths therefore contribute nearly equal fluxes.

At 1~TeV the three models give $E^2\Phi=2.9\times10^{-15}$, $4.7\times10^{-15}$, and $2.6\times10^{-14}\fl$, respectively (Fig.~\ref{fig:spectrum}).
The corona ($r<3\Rsun$) contributes $1.8\times10^{-15}$ to $2.5\times10^{-14}\fl$.
The wind adds $(0.9$--$1.1)\times10^{-15}\fl$, or 4--40\% of the total.
The corona thus dominates the flux within $5^\circ$ and its variation across models.

At 1~TeV the gas brightness immediately outside the limb is $4\times10^{-7}$ to $1.4\times10^{-5}$ times the mean disk brightness (Fig.~\ref{fig:brightness}).
At $5^\circ$ this ratio falls to $2\times10^{-10}$.
Beyond $0.8^\circ$, each sightline lies entirely in the wind.
From $2^\circ$ to $60^\circ$ the brightness stays within 20\% of a $1/\theta$ profile in all three models.
Between $5^\circ$ and $90^\circ$ the wind contributes $(1.0$--$1.3)\times10^{-14}\fl$.
For the two lower-density models, 70--80\% of the gas flux within $90^\circ$ therefore lies outside the $5^\circ$ cone.

Banik et al.~\cite{Banik2017} give the differential coronal flux at Earth in their Eq.~(13) and plot its integral above threshold in their Fig.~3.
Their CR normalization at 1~TeV is 1.9 times ours, and the comparison curve in Fig.~\ref{fig:spectrum} omits flavor mixing, which roughly halves the $\numu$ flux.
With their CR spectrum and gas density, Eq.~\eqref{eq:had} gives 1.7 times their integral flux above 1~TeV.
This residual difference remains unexplained.

The green band spans the density models and excludes variations with latitude and solar activity.
We assume straight CR paths, although the CR Sun shadow shows magnetic deflection at tens of TeV~\cite{IceCubeShadow2021,LHAASO2024shadow}.
The outer halo is less sensitive to deflection because a 1~TeV proton has a gyroradius of about 4~AU in a typical field near Earth.
Equal flavor fractions are most reliable below 100~TeV.
Above a few PeV, oscillations no longer average out over 1~AU, and the muon flavor fraction can approach twice our adopted value.

\section{Kinematics of boosted solar neutrinos}
\label{sec:kin}

In the solar frame, a fusion neutrino of four-momentum $k$ and energy $\epsilon$ meets a CR of four-momentum $P$, mass $M$ and energy $\Ecr\gg M$.
Let $\psi$ be the angle between their momenta.
We set the speed of light $c=1$ in the kinematic relations.
The squared center-of-mass energy $s=(k+P)^2$ fixes the neutrino energy $\epss$ in the CR rest frame,
\begin{equation}
 s-M^2=2k\cdot P=2M\epss\simeq2\Ecr\epsilon(1-\cos\psi).
\label{eq:s}
\end{equation}

Let $k'$, $\EB$ and $m_\chi$ denote the four-momentum, solar-frame energy and mass of the boosted particle.
For a neutrino, $m_\chi=0$ and $\EB$ is the observed energy $E$.
The invariant momentum transfer $Q^2=-(k-k')^2$ satisfies $Q^2+m_\chi^2=2k\cdot k'$.
For emission nearly parallel to the CR, the energy fraction $z$ carried by this particle and its energy obey
\begin{equation}
 z\equiv\frac{\EB}{\Ecr}\simeq\frac{Q^2+m_\chi^2}{s-M^2},
 \qquad
 \EB\simeq\frac{Q^2+m_\chi^2}{2\epsilon(1-\cos\psi)} .
\label{eq:identity}
\end{equation}
At fixed $\epsilon$ and $\psi$, the momentum transfer required for a given $\EB$ is independent of $\Ecr$.
For typical solar neutrinos,
\begin{equation}
 Q^2+m_\chi^2\simeq0.9\,\mathrm{GeV}^2
 \left(\frac{\EB}{1\,\mathrm{TeV}}\right)
 \left(\frac{\epsilon}{0.3\,\mathrm{MeV}}\right)
 \left(\frac{1-\cos\psi}{1.5}\right).
\label{eq:Q2}
\end{equation}
A TeV neutrino thus requires $Q^2$ of order $1\,\mathrm{GeV}^2$.
At these angles, a small-$Q^2$ enhancement from a light mediator favors lower neutrino energies.
For a nucleus of mass number $A$, coherence requires a momentum transfer $Q=\sqrt{Q^2}\lesssim0.16\,A^{-1/3}\,\mathrm{GeV}$, or $\EB\lesssim30\,A^{-2/3}\,\mathrm{GeV}$ for the reference kinematics.
Proton form factors suppress elastic scattering above $\EB\sim0.8\,\mathrm{TeV}$.

For a CR nucleon, a typical $pp$ fusion neutrino with $\epsilon=0.27\,\mathrm{MeV}$ and $1-\cos\psi=1.5$ gives $\epss\simeq4.3\times10^{-4}\Ecr$.
CR energies of 250~GeV to $2\times10^9\,\mathrm{GeV}$ thus probe neutrino energies of about 0.1~GeV to 1~PeV in the nucleon rest frame.

\section{The boosted halo in the Standard Model}
\label{sec:sm}

Each solar fusion reaction $i$ supplies a local neutrino number density $n_{\nu,i}(r)$.
In the thin-target limit their contributions to the differential intensity $I_{\rm B}$ of boosted neutrinos add linearly,
\begin{equation}
\begin{aligned}
 I_{\rm B}(\EB,\theta)
 &=\sum_i\int_{\los}\dd\ell\,n_{\nu,i}(r)\\[-2pt]
 &\quad\times\int\dd\Ecr\,J(\Ecr)
 \left\langle (1-\cos\psi)\frac{\dd\sigma}{\dd\EB}\right\rangle_i .
\end{aligned}
\label{eq:flux}
\end{equation}
The first integral runs along the line of sight (los) from Earth.
We approximate the differential CR nucleon intensity by $J(\Ecr)=2J_p(\Ecr)$.
The brackets average over the normalized incident neutrino spectrum of reaction $i$~\cite{Vitagliano2020}.
The factor $1-\cos\psi$ accounts for the relative flux, and $\dd\sigma/\dd\EB$ is the neutrino--nucleon cross section differential in the outgoing energy.

Let $\Phi_{\nu,i}^{\rm tot}$ be the number flux of unscattered neutrinos from reaction $i$ at Earth, integrated over energy~\cite{Vinyoles2017}.
For neutrinos streaming radially at speed $c$, $n_{\nu,i}(r)=(\Phi_{\nu,i}^{\rm tot}/c)(D/r)^2$.
For the $pp$ reaction, the neutrino density at Earth is $n_{\nu,pp}(D)=2.0\,\mathrm{cm}^{-3}$.
Along a ray tangent to the Sun, the far side supplies a neutrino column $\pi n_{\nu,pp}(D)D^2/(2\Rsun)\simeq10^{16}\,\mathrm{cm}^{-2}$.
Collisions there are preferentially head-on.
At $\epss\sim1\,\mathrm{GeV}$ the neutral-current cross section depends on the target and reaction channels~\cite{FormaggioZeller2012,PDG2024}.
For example, $4\times10^{-39}\cm$ per nucleon gives a scattering probability of $4\times10^{-23}$.

We distribute the total Standard Model (SM) neutral-current cross section $\sigma_{\rm NC}(\epss)$ uniformly in $z$ over $0<z<1$.
This favors large energy transfers relative to a spectrum suppressed at high $Q^2$ by form factors and parton distributions.
We estimate that hadron decays add at most one third of the scattered-neutrino contribution.
We compare the sum over all boosted flavors with $\numu$ searches and neglect the CR Sun shadow.

Integrating $I_{\rm B}$ over the $5^\circ$ cone gives the differential flux $\Phi_{\rm B}(\EB)$.
We find $\EB^2\Phi_{\rm B}=7\times10^{-28}\fl$ at 1~TeV and a peak of about $3\times10^{-27}\fl$ near 1~PeV (Fig.~\ref{fig:spectrum} and Table~\ref{tab:flux}).
Where $\sigma_{\rm NC}$ grows linearly with $\epss\propto\Ecr$, the neutrino spectrum is harder than the CR spectrum by about one power of energy.
As this growth slows, the energy flux flattens and turns over near the steepening of the CR spectrum (the knee).

Outside the disk, $n_{\nu,i}\propto r^{-2}$ again gives a $1/\theta$ profile.
At the limb, $\EB^2 I_{\rm B}\simeq3\times10^{-25}\fl\sr$ at 1~TeV, about $3\times10^{-21}$ of the mean disk brightness.
Neutrinos from behind the disk cross the Sun.
We estimate an optical depth along a diameter of about one at 100~GeV and ten at 1~TeV, suppressing the central signal (Fig.~\ref{fig:brightness}).

\section{Constraints on the boosted halo from Earth opacity}
\label{sec:max}

In the CR rest frame, Eq.~\eqref{eq:process} describes neutrino scattering on a stationary target.
For a Lorentz-invariant interaction with environment-independent couplings, the cross section at fixed $s$ and $Q^2$ is the same in the heliosphere and the Earth.
Neutrino transmission through the Earth can then constrain the boosted flux.

\subsection{Energy transfer in the two frames}

For a CR nucleon of mass $M$, let $\epsilon^{\prime *}$ be the outgoing neutrino energy in the nucleon rest frame.
The inelasticity $y=1-\epsilon^{\prime *}/\epss$ is the fraction of energy the neutrino loses in that frame.
We write $z_s\equiv z=\EB/\Ecr$ for the fraction of CR energy carried by the scattered neutrino in the solar frame.
For a free nucleon, the Bjorken variable $x=Q^2/(2M\epss y)$ lies between zero and one.
Equations~\eqref{eq:s} and \eqref{eq:identity} give, at leading order in the boost,
\begin{equation}
 z_s\simeq xy\leq y .
\label{eq:xy}
\end{equation}
A neutrino that acquires half the CR energy must therefore lose at least half its energy in the nucleon rest frame.

Decays of excited nucleons or other products can generate secondary neutrinos.
Let $Z$ be the fraction of CR energy carried by the scattered and secondary neutrinos together.
If the remaining system contains a baryon and has invariant mass at least $M$, then
\begin{equation}
 \frac{Z}{1-Z}\leq z_s+\frac{2\epss y}{M}
 \leq y\left(1+\frac{2\epss}{M}\right).
\label{eq:Z}
\end{equation}

In the nucleon rest frame, choose the longitudinal axis opposite to the incident neutrino.
For any four-momentum $p$, define $p^\pm=p^0\pm p_\parallel$, where $p^0$ is the energy and $p_\parallel$ the momentum along that axis.
For $\Ecr\gg M$ at fixed $\psi\ne0$, this axis approaches the boost direction, so solar-frame energy fractions reduce to plus-momentum fractions.
The initial $(+,-)$ components are $(M,M+2\epss)$.
The scattered neutrino has $k^{\prime+}=Q^2/(2\epss)\simeq Mz_s$ and $k^{\prime-}=2\epss(1-y)-k^{\prime+}$.
Let $R$ be the total four-momentum of all non-neutrino products.
Then $R^+\simeq M(1-Z)$ and $R^-\leq M+2\epss y+Mz_s$, since secondary neutrinos have nonnegative minus momenta.
Inserting these expressions into $M^2\leq R^2\leq R^+R^-$ yields Eq.~\eqref{eq:Z}.
We also checked this inequality with a Monte Carlo sample of multibody final states.

\subsection{An estimate from Earth opacity}

Upgoing samples range from sub-GeV atmospheric neutrinos in Super-Kamiokande~\cite{SK1998} to TeV and higher energies in IceCube~\cite{IceCubeXS2017}.
Integrating the density of the Preliminary Reference Earth Model (PREM)~\cite{PREM1981} along a diameter gives the mass column $X_\oplus\simeq1.1\times10^{10}\,\mathrm{g\,cm^{-2}}$.
The nucleon column is $N_A X_\oplus$, where $N_A\simeq6.02\times10^{23}$ is the number of nucleons per gram.

For an additional interaction of cross section $\sigma$ per nucleon, the mean inelasticity is $\langle y\rangle=\sigma^{-1}\int y\,\dd\sigma$.
Requiring the energy-loss optical depth $N_A X_\oplus\sigma\langle y\rangle$ to be at most of order unity sets the opacity scale $\sigma_\oplus$,
\begin{equation}
 \sigma\langle y\rangle\lesssim
 \frac{1}{N_A X_\oplus}\simeq1.5\times10^{-34}\cm
 \equiv\sigma_\oplus .
\label{eq:earth}
\end{equation}
We use this scale for $0.1\,\mathrm{GeV}\lesssim\epss\lesssim30\,\mathrm{TeV}$, assuming that energy loss would measurably distort the transmitted spectrum and scattering resolves individual nucleons.
Nuclear effects can modify the estimate at small momentum transfer.

At higher energies, SM absorption becomes appreciable.
Over 6.3--980~TeV, IceCube measured a neutrino--nucleon cross section of $1.30^{+0.21}_{-0.19}\,(\mathrm{stat}){}^{+0.39}_{-0.43}\,(\mathrm{syst})$ times the SM prediction~\cite{IceCubeXS2017}.
For $30\,\mathrm{TeV}<\epss\lesssim1\,\mathrm{PeV}$ we allow an additional $\sigma\langle y\rangle$ of up to $2\sigma_{\nu N}^{\rm SM}$, where $\sigma_{\nu N}^{\rm SM}$ is the total SM cross section for a neutrino scattering on a nucleon $N$.
This extrapolates a fit that assumes SM kinematics.
We denote the adopted upper estimate of $\sigma\langle y\rangle$ in both regimes by $\slab(\epss)$.
It carries no assigned confidence level for a general new interaction.

\subsection{A bound on the energy flux}

A CR can supply at most $Z\Ecr$ to neutrinos.
Equation~\eqref{eq:Z} implies the looser bound $Z\leq y(1+2\epss/M)$, linear in $y$.
We can thus use $\sigma\langle y\rangle$ without specifying the final-state multiplicity.
Define the kinematic weight $w=1$ for the scattered neutrino alone and $w=1+2\epss/M$ when secondaries are included.

Let $W(>E_0)$ be the boosted energy flux above neutrino energy $E_0$ in the $5^\circ$ cone $\Delta\Omega$.
This requires $\Ecr\gtrsim E_0$.
Writing $E'$ for the outgoing neutrino energy, we obtain
\begin{equation}
\begin{aligned}
 &W(>E_0)\equiv\int_{E_0}^{\infty}\dd E'\,E'\,\Phi_{\rm B}(E')\\
 &\quad\leq\sum_i\int_{\Delta\Omega}\dd\Omega\int_{\los}\dd\ell\,n_{\nu,i}(r)\\
 &\qquad\times\int_{E_0}^{\infty}\!\dd\Ecr\,\Ecr J(\Ecr)
 \left\langle(1-\cos\psi)\,\slab(\epss)\,w\right\rangle_i ,
\end{aligned}
\label{eq:W}
\end{equation}
where we restrict both sides to the range of $\epss$ covered by the opacity estimate.
The mean energy flux per logarithmic interval over the decade starting at $E_0$ satisfies
\[
 \overline{E^2\Phi_{\rm B}}(E_0)
 \equiv\frac{1}{\ln 10}\int_{E_0}^{10E_0}\dd E'\,E'\Phi_{\rm B}(E')
 \leq\frac{W(>E_0)}{\ln 10}.
\]
The solid blue curves bound the mean flux with $E_0=E$ in Fig.~\ref{fig:spectrum} and the corresponding mean surface brightness with $E_0=1\,\mathrm{TeV}$ in Fig.~\ref{fig:brightness}.
A narrow feature can exceed the mean locally.

For CR nucleons, the 1--10~TeV bound for the scattered neutrino is $9\times10^{-23}\fl$.
Including secondary neutrinos raises it to $5\times10^{-21}\fl$.
About 40\% of the latter comes from $\epss>30\,\mathrm{TeV}$, where the result depends on our interpretation of the IceCube absorption measurement.

Let $J_{e^\pm}=J_{e^-}+J_{e^+}$ denote the combined differential intensity of CR electrons and positrons.
At 1~TeV, DAMPE data~\cite{DAMPE2019,DAMPEelectron2017} give $J_{e^\pm}/(2J_p)\simeq7\times10^{-4}$.
Charge conservation requires the final charged system to have at least the electron mass $m_e$, so Eq.~\eqref{eq:Z} applies with $M$ replaced by $m_e$.
At fixed $\Ecr$, $\epsilon$ and $\psi$, Eq.~\eqref{eq:s} gives $\epss\propto1/M$.
Replacing a nucleon by an electron therefore increases $2\epss/M$ by $(M/m_e)^2\simeq3.4\times10^6$.
For 0.47 electrons per nucleon in the Earth, the opacity scale per electron is $\sigma_\oplus/0.47$.
Above 2.63~TeV we extrapolate the DAMPE fit~\cite{DAMPEelectron2017}, whose high-energy spectral index of 3.92 is smaller than the H.E.S.S. value of 4.49~\cite{HESSelectron2024}.

Combining the nucleon and lepton contributions, we obtain an upper bound of $4\times10^{-19}\fl$ on the 1--10~TeV mean.
The $e^\pm$ term dominates this bound for $E_0\lesssim1\,\mathrm{PeV}$ because of the larger weight for secondaries.
The relative yields depend on the interaction model.

\subsection{Scope of the estimate}

The kinematic argument applies to light mediators, resonances and heavy unstable states.
The numerical bound requires observable energy loss in the Earth and depends on flavor, regeneration and any sharp energy dependence within an experimental bin.
Complementary probes include charged-current measurements at the Large Hadron Collider~\cite{FASER2024XS,FASER2025XS,SND2026XS}, cross-section determinations using IceCube data~\cite{IceCubeXS2017,Hajjar2026,BustamanteConnolly2019,IceCubeXS2021}, and an upper limit on neutral-current scattering~\cite{Francener2026}.
Their reach depends on event selection.

A coupling restricted to $\nu_\tau$ above $\epss\sim100\,\mathrm{GeV}$ lies beyond the main reach of atmospheric $\nu_\tau$ appearance measurements~\cite{SKtau2018,DeepCoreTau2019}.
At MeV energies, observations of solar neutrinos~\cite{Borexino2021,SK2016} probe solar transparency. The $^8$B spectrum extends to about 15~MeV, with a smaller flux at higher energies from $^3\mathrm{He}+p$ fusion (the $hep$ reaction)~\cite{Vitagliano2020}.
Our opacity prescription extends to 1~PeV. The ultrahigh-energy KM3NeT event~\cite{KM3NeT2025} provides a separate constraint near $\sqrt{s}\sim20\,\mathrm{TeV}$~\cite{Bertolez2026}.

\section{Comparison with solar neutrino searches}
\label{sec:comp}

\begin{table}[t]
\centering
\caption{Energy fluxes within $5^\circ$ in $\mathrm{GeV\,cm^{-2}\,s^{-1}}$.
The upper block gives $E^2\Phi(E)$ at neutrino energy $E$.
Disk and gas entries count $\numu$ at Earth. For gas outside the limb, \emph{low} and \emph{high} denote the minimum and maximum fluxes across the three models.
All boosted entries sum over flavors.
The lower block bounds the logarithmic mean over $[E,10E]$.
Its first row includes CR nucleons ($N$), electrons and positrons ($e^\pm$). The next two use CR nucleons alone, with and without secondary neutrinos, respectively.}
\label{tab:flux}
\footnotesize
\setlength{\tabcolsep}{1.0pt}
\renewcommand{\arraystretch}{1.15}
\begin{tabular*}{\columnwidth}{@{\extracolsep{\fill}}lccccc@{}}
\toprule
$E$ (TeV) & 0.1 & 1 & 10 & $10^2$ & $10^3$ \\
\midrule
Disk & $7\times10^{-8}$ & $7\times10^{-9}$ & $7\times10^{-10}$ & $4\times10^{-11}$ & $8\times10^{-13}$ \\
Gas, low & $1.1\times10^{-14}$ & $2.9\times10^{-15}$ & $6\times10^{-16}$ & $9\times10^{-17}$ & $8\times10^{-18}$ \\
Gas, high & $1.0\times10^{-13}$ & $2.6\times10^{-14}$ & $5\times10^{-15}$ & $8\times10^{-16}$ & $7\times10^{-17}$ \\
Boosted, SM & $3\times10^{-28}$ & $7\times10^{-28}$ & $1.7\times10^{-27}$ & $2.4\times10^{-27}$ & $3\times10^{-27}$ \\
\midrule
\multicolumn{6}{@{}l}{\emph{Boosted flux, conditional upper estimates per decade}}\\
$N$ and $e^\pm$ & $1.3\times10^{-18}$ & $4\times10^{-19}$ & $9\times10^{-20}$ & $3\times10^{-20}$ & $4\times10^{-21}$ \\
Nucleons & $5\times10^{-21}$ & $5\times10^{-21}$ & $4\times10^{-21}$ & $4\times10^{-21}$ & $3\times10^{-21}$ \\
Scattered $\nu$ & $2.5\times10^{-22}$ & $9\times10^{-23}$ & $1.9\times10^{-23}$ & $3\times10^{-24}$ & $3\times10^{-25}$ \\
\bottomrule
\end{tabular*}
\end{table}

For the disk benchmark in Fig.~\ref{fig:spectrum} and Table~\ref{tab:flux}, we use the spectral shape of Ingelman and Thunman~\cite{Ingelman1996}.
Our 1~TeV normalization, $E^2\Phi_{\numu}\simeq7\times10^{-9}\fl$, is about half their attenuated flux before oscillations, consistent with the approximate flavor correction of Ng et al.~\cite{Ng2017}.

At 1~TeV, IceCube's seven-year search~\cite{IceCubeSolar2021} gives a 90\% confidence upper limit of about $10^{-7}\fl$ for its baseline model.
ANTARES obtained $7\times10^{-8}\fl$~\cite{ANTARESSolar2022}.
The ten-year IceCube result~\cite{IceCubeSolar10yr2025} corresponds to roughly \mbox{$2\times10^{-8}\fl$} for the nominal model~\cite{Arguelles2017}.
The black curves in Fig.~\ref{fig:spectrum} illustrate the two IceCube normalizations using the red disk spectrum.
Constraining the extended halo requires its own angular and spectral templates folded with the detector response.

At 1~TeV the gas flux is about $10^{-7}$--$10^{-6}$ times the ten-year disk benchmark.
In a background-limited search, sensitivity scales with the square root of exposure.
IceCube-Gen2 projects a fivefold gain in point-source sensitivity~\cite{IceCubeGen2}, and KM3NeT/ARCA provides additional exposure~\cite{KM3NeTLoI2016}.
For a northern $E^{-2}$ point source, IceCube quotes a discovery potential below $10^{-9}\fl$~\cite{IceCubePS2017}.

One background is diffuse Galactic emission.
The interstellar column of neutral atomic hydrogen is typically $\sim10^{20}\,\mathrm{cm}^{-2}$ at high Galactic latitudes and larger near the plane~\cite{HI4PI2016}.
The solar gas column falls from $6\times10^{16}\,\mathrm{cm}^{-2}$ at $0.8^\circ$ to $3\times10^{15}\,\mathrm{cm}^{-2}$ at $5^\circ$.
For comparable CR intensities, Eq.~\eqref{eq:had} therefore predicts Galactic emission thousands of times brighter than the wind.
As the Sun moves by about $1^\circ$ per day, comparing each region with and without the Sun could isolate a solar signal, as in the Fermi-LAT analysis~\cite{FermiSun2011}.

Both components move with the Sun and scale approximately as $1/\theta$ in the outer halo.
At 1~TeV the SM boosted flux is of order $10^{-13}$ times the gas flux.
Throughout 1--10~TeV, all three gas models give $E^2\Phi\geq6\times10^{-16}\fl$ (Fig.~\ref{fig:spectrum}).
The mean gas flux is thus at least $1.5\times10^3$ times the bound on the mean boosted flux.
The gas halo is an irreducible foreground in an angular search.

\section{Conclusions}
\label{sec:concl}

The surface brightness of the solar wind halo follows $1/\theta$ to within 20\% from $2^\circ$ to $60^\circ$.
The corona dominates within $5^\circ$. At 1~TeV the wind contributes \mbox{$(1.0$--$1.3)\times10^{-14}\fl$} between $5^\circ$ and $90^\circ$.
For the two lower-density models, most of the gas flux lies outside the usual solar search cone.

CRs that upscatter solar fusion neutrinos produce a second halo with a similar $1/\theta$ profile outside the disk.
An angular fit to the outer halo is therefore sensitive mainly to the sum of the two fluxes.
At 1~TeV the SM predicts an all-flavor energy flux of \mbox{$\EB^2\Phi_{\rm B}=7\times10^{-28}\fl$} within $5^\circ$.

A neutrino that gains energy in the solar frame loses energy in the CR rest frame.
Under the assumptions of Sec.~\ref{sec:max}, Earth opacity sets an upper bound of \mbox{$4\times10^{-19}\fl$} on the logarithmic mean of the boosted flux over 1--10~TeV.

The same argument applies to other neutrino backgrounds.
For example, CR scattering on supernova neutrinos can reach $\sqrt{s}\sim100\,\mathrm{TeV}$~\cite{HerreraHoriuchi2026SN}.
For a stationary nucleon, $\sqrt{s}=10$--$100\,\mathrm{TeV}$ corresponds to $\epss\simeq5\times10^7$--$5\times10^9\,\mathrm{GeV}$, above the energy range of our opacity estimate.
From the KM3NeT event~\cite{KM3NeT2025}, Bert\'olez-Mart\'inez and Hooper~\cite{Bertolez2026} inferred a one-sided 95\% confidence upper limit of $26\,\sigma_{\nu N}^{\rm SM}$ at $\sqrt{s}\simeq20\,\mathrm{TeV}$.
At $\epss\gtrsim10^9\,\mathrm{GeV}$, air-shower arrays can also test interactions that produce high-multiplicity final states~\cite{JhoPark2021}.

\section*{Acknowledgments}
This work was supported by National Research Foundation of Korea (NRF) grants funded by the Korean government (MSIT), Nos.~\mbox{RS-2024-00340153} and \mbox{RS-2026-25607498}.

\section*{Declaration of generative AI use}
The author used Claude Fable 5.2 to write and execute numerical scripts and to prepare the figures. The author also used ChatGPT (OpenAI) for editorial assistance, reference checks, and revision of the labels and legends in Figs.~\ref{fig:spectrum} and \ref{fig:brightness}.
The author independently verified the calculations and takes responsibility for the content of this article.

\begingroup
\footnotesize
\setlength{\bibsep}{1.3pt plus 0.2pt}
\raggedright
\hypersetup{urlcolor=linkblue}
\balance
\bibliographystyle{plb-compact}
\bibliography{refs}
\endgroup
\end{document}